\documentclass[12pt]{article}
\usepackage{hyperref}
\usepackage[top=2cm,bottom=3cm,left=2cm,right=2cm]{geometry}
\usepackage{graphicx}
\usepackage{amsmath}
\usepackage{amssymb} 
\usepackage{subcaption}

\begin{document}
	
	\begin{titlepage}
		
		\hfill \today
		\begin{center}
			\vskip 2cm
			
			{\Large \bf {The Poincar\'e--Hopf theorem implies the dilaton theorem}
			}
			
			\vskip 2.0cm
			{\large {Atakan Hilmi F{\i}rat}}
			
			\vskip 1cm
			
			{\em  \hskip -.1truecm
				Arnold Sommerfeld Center for Theoretical Physics, \\
				Ludwig-Maximilians-Universität München, \\
				Theresienstraße 37, 80333 Munich, Germany
				\\
				\vskip 1cm
				Max-Planck-Institut f\"ur Physik (Werner-Heisenberg-Institut),\\
				Boltzmannstraße 8, 85748 Garching, Germany
				\\
				\vskip 1cm
				\tt \href{mailto:firat@mpp.mpg.de}{firat@mpp.mpg.de} \vskip 5pt }
			
			\vskip 2.0cm
			{\bf Abstract}
			
		\end{center}
		\vskip 0.25cm
		\noindent
		\begin{narrower}
			\baselineskip15pt 
			
			\noindent Using the Poincar\'e--Hopf theorem, we establish the dilaton theorem in bosonic closed string field theory without relying on the local coordinates around the ghost dilaton insertions.
			
		\end{narrower}
	\end{titlepage}
	
\noindent The proof of the dilaton theorem in string field theory involves an identity that exchanges the ghost dilaton insertions with multiplication by the Euler characteristic of the surface $\Sigma$ underlying the off-shell string amplitude. Such an identity was derived in~\cite{Bergman:1994qq,Rahman:1995ee} by introducing fiducial conformal metrics on Riemann surfaces---refer to equation (6.13) in~\cite{Bergman:1994qq} by Bergman and Zwiebach; also see the recent summary in~\cite{Sen:2024nfd} and older works~\cite{Distler:1991au,Distler:1990ea}. The goal of this brief paper is to demonstrate that neither introducing metrics nor explicitly evaluating the ghost dilaton insertions is required for its derivation. The identity in question merely follows from the obstruction of continuously introducing phases for the local coordinates around the ghost dilaton insertions over the surfaces (with the prescribed boundary conditions). This places the dilaton theorem in a broader topological~context.
	
In order to argue for this, we begin by considering an operator-valued $p$-form $\langle \Omega_p | $ on the bundle $\widehat{\mathcal{P}}_{g,n+1} \to \mathcal{M}_{g,n+1}$ over the moduli space of Riemann surfaces of genus $g$ with $n+1$ punctures, the fibers of which parameterize the choice of local coordinates $w_i$ around the punctures up to phase. The definitions here are standard in string field theory, and we use the conventions in~\cite{Erler:2019loq} for the operator-valued forms, which handle the signs efficiently. We insert the ghost dilaton state
\begin{align} \label{eq:1}
	| D \rangle = Q | \eta \rangle 
	\quad \quad \text{where} \quad \quad
	|\eta \rangle = c_0^- | 0 \rangle = {1 \over 2} (c_0 - \overline{c}_0) |0 \rangle \, ,
\end{align}
which is nontrivial in the semirelative BRST cohomology, at the ``zeroth'' entry of $\langle \Omega_p |$ and obtain the $p$-form $\langle \Omega_p | D \rangle$ on $\widehat{\mathcal{P}}_{g,n+1}$. Here $Q$ is the BRST operator and $|0\rangle$ is the $SL(2,\mathbb{C})$-invariant vacuum. We always insert the ghost dilaton and the associated state $|\eta \rangle$ at the zeroth puncture using the local coordinates $w_0$. We stress that these states are~\emph{not} weight-$(0,0)$ primaries, so the differential forms depend on the choice of $w_0$ in general.

Expressing the ghost dilaton as in~\eqref{eq:1} immediately suggests pulling out $Q$ acting on $| \eta \rangle$ in $\langle \Omega_p | D \rangle$ and exchanging it with the exterior derivative on the moduli space via the BRST identity. However, this can only be achieved if we specify the phases of the local coordinates $w_0$ around the zeroth puncture given that $b_0^- |\eta \rangle = |0\rangle \neq 0$. Having done so, we are led to the relation
\begin{align} \label{eq:3}
		\langle \Omega_p | D \rangle  = 
		- d \langle \Omega_{p-1} | \eta \rangle
		+ \langle \Omega_p | \eta \rangle \mathbb{Q} 
\end{align}
on $\widehat{\mathcal{P}}_{g,n+1}'$, where the prime indicates that, in contrast to $\widehat{\mathcal{P}}_{g,n+1}$, the phases of $w_0$ are retained in this bundle. Here we introduced the operator
\begin{align}
	\mathbb{Q} = Q \otimes \mathbb{I}^{\otimes (n-1)} 
	+ \mathbb{I} \otimes Q \otimes \mathbb{I}^{\otimes (n-2)}
	+ \cdots
	+  \mathbb{I}^{\otimes (n-1)}  \otimes Q \, ,
\end{align}
acting on $n$ state insertions.

Next, we note that there exists a $U(1)$ action that rotates the local coordinates $w_0$ around the zeroth puncture on $\widehat{\mathcal{P}}_{g,n+1}'$ given by $w_0 \mapsto e^{i \theta} w_0$. Let the vector field $V$ on $\widehat{\mathcal{P}}_{g,n+1}'$ be its generator. Contracting this vector field with the $p$-form $\langle \Omega_p | $ gives rise to
\begin{align} \label{eq:4}
	\iota_V \langle \Omega_p | = 
	\langle \Omega_{p-1}|  i b_0^- \otimes \mathbb{I}^{\otimes n} \, , 
\end{align}
because the Schiffer vector associated with the (holomorphic) rotation $w_0 \mapsto e^{i \theta} w_0$ is $i w_0$, which leads to inserting the operator $i b_0^-$ at the zeroth entry. By Cartan's magic formula $\mathcal{L}_V = \iota_V d + d \iota_V$ for the Lie derivative and the BRST identity, we additionally have
\begin{align}
	\mathcal{L}_V \langle \Omega_p | 
	= - \langle \Omega_{p} | i L_0^- \otimes  \mathbb{I}^{\otimes n} \, .
\end{align}
Inserting $| \eta \rangle$ at the zeroth entry yields
\begin{align} \label{eq:5}
	\iota_V \langle \Omega_p | \eta \rangle  = 
	i \langle \Omega_{p-1} | 0 \rangle
	= - {1 \over 2 \pi} \pi^\ast \langle \Omega_{p-1} | \, ,
	\quad \quad 
	\mathcal{L}_V \langle \Omega_p | \eta \rangle  =  0 \, ,
\end{align}
by the commutation relation $[b_0^-, c_0^-] = 1$, the normalization of the amplitudes, and $L_0^- | \eta \rangle = 0$. We denote the projection forgetting the zeroth puncture by $\pi : \widehat{\mathcal{P}}_{g,n+1} \to \widehat{\mathcal{P}}_{g,n}$. Note that we used the fact that inserting the vacuum $|0 \rangle$ ``closes'' the zeroth puncture above, which leads to an operator-valued $(p-1)$-form pulled back from $\widehat{\mathcal{P}}_{g,n}$ at the last step of the first equation.

Using the vector field $V$, we may introduce a~\emph{connection} $A$, which is defined to be an ordinary $1$-form on $\widehat{\mathcal{P}}'_{g,n+1}$ obeying
\begin{align} \label{eq:6}
	\mathcal{L}_V A = 0 \, , \quad \quad 
	\iota_V A = 1 \, .
\end{align}
The aim of introducing this $1$-form is to distinguish the ``vertical'' direction (i.e., the direction defined by the vector field $V$ describing the phase deformations) from the rest of the ``horizontal'' directions along $\widehat{\mathcal{P}}_{g,n+1}$. Accordingly, we define the horizontal part of the forms as
\begin{align} \label{eq:7}
	\text{hor}_A \langle \Omega_p | = \langle \Omega_p | - A \wedge \iota_V  \langle \Omega_{p} | \, ,
\end{align}
which by construction satisfies
\begin{align} \label{eq:8}
	\iota_V \text{hor}_A \langle \Omega_p | = 0 \, .
\end{align}
We mention an example of $A$ at the end, but for now it is sufficient to state that an object satisfying~\eqref{eq:6} on $\widehat{\mathcal{P}}'_{g,n+1}$ exists. This can be seen by taking $A = d \theta$ locally on $\widehat{\mathcal{P}}'_{g,n+1}$, where $\theta$ parameterizes the phase of the local coordinates $w_0$ around the zeroth puncture, and gluing them into a global form. The resulting connection is not unique in general. Nonetheless, we see that its curvature $F_A = dA$ is closed, horizontal, and invariant:
\begin{align}
	0 = \mathcal{L}_V A =  (\iota_V d + d \iota_V ) A = \iota_V F_A + d \, 1 = \iota_V F_A 
	\quad \implies \quad 
	\mathcal{L}_V F_A = 0\, .
\end{align}
These show that $F_A$ descends to a (possibly nontrivial) ordinary closed $2$-form on $\widehat{\mathcal{P}}_{g,n+1}$.

The connection $A$ allows us to further process the identity~\eqref{eq:3} since the argument of the exterior derivative in its first term can now be decomposed as
\begin{align} \label{eq:10}
	\langle \Omega_{p-1} |\eta \rangle = 
	\text{hor}_A \langle \Omega_{p-1} | \eta \rangle
	- {A \over 2 \pi} \wedge \pi^\ast \langle \Omega_{p-2} | \, ,
\end{align}
in view of the contraction~\eqref{eq:5}. This results in
\begin{align}
	d \langle \Omega_{p-1} | \eta \rangle
	= d \, \text{hor}_A \langle \Omega_{p-1} | \eta \rangle 
	- { F_A \over 2 \pi } \wedge \pi^\ast \langle \Omega_{p-2} |
	- {A \over 2 \pi} \wedge \pi^\ast \langle \Omega_{p-1} | \mathbb{Q} \, ,
\end{align}
where we use the BRST identity on $\widehat{\mathcal{P}}_{g,n}$ for the last term. Combining it with the second term in~\eqref{eq:3}, we find the total expression collects into
\begin{align} \label{eq:11}
	\langle \Omega_p | D \rangle  =  
	{ F_A \over 2 \pi } \wedge \pi^\ast \langle \Omega_{p-2} |
	- d \, \text{hor}_A \langle \Omega_{p-1} | \eta \rangle 
	+ \text{hor}_A  \langle \Omega_p | \eta \rangle \mathbb{Q} \, , 
\end{align}
after using the definition~\eqref{eq:7}. This identity holds on $\widehat{\mathcal{P}}_{g,n+1}$: the forms above are horizontal and invariant under the flow defined by $V$ by the discussion above and Cartan calculus, hence they naturally descend. A particularly interesting term in~\eqref{eq:11} is the first one, since it can be interpreted as representing the characteristic class of the $U(1)$ bundle $\widehat{\mathcal{P}}_{g,n+1}' \to \widehat{\mathcal{P}}_{g,n+1}$ formed by the phases.

\begin{figure}[t]
	\centering
	\includegraphics[scale=1]{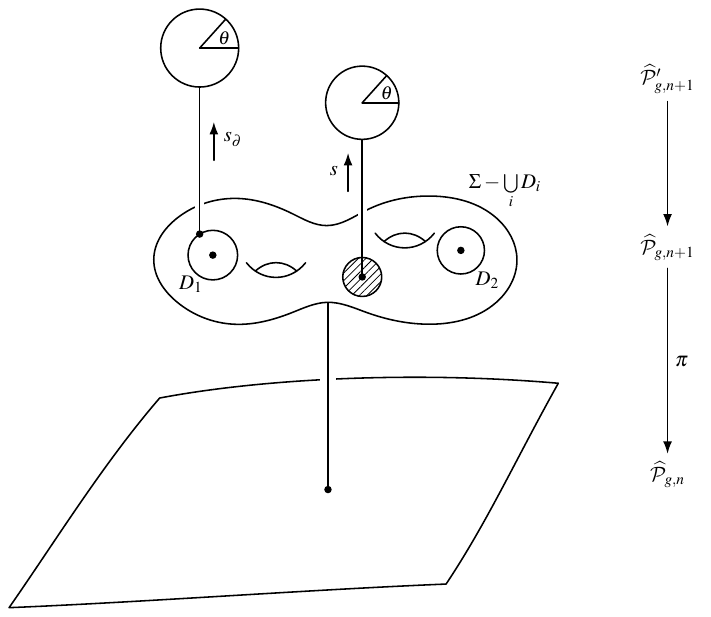}
	\caption{Sketch of the bundle geometry. The shaded patch on $\Sigma - \cup_i D_i$ represents the local coordinates $w_0$ around the zeroth puncture at which the ghost dilaton is inserted.\label{fig}}
\end{figure}

We need to integrate~\eqref{eq:11} over the possible positions for the ghost dilaton insertion in order to derive the Bergman--Zwiebach identity mentioned at the beginning. Following~\cite{Bergman:1994qq}, the ghost dilaton is inserted everywhere in the complement of the local coordinate patches $D_i$ around the other punctures using arbitrary (but continuously varying) coordinates $w_0$.\footnote{The coordinate charts of $w_0$ may overlap with $D_i$. However this remains harmless since the dependence on the size of the local coordinates (i.e., the dependence on the mapping radius of $w_0$) always cancels for the $| D \rangle$ and $| \eta \rangle$ insertions and the size can be taken to zero after evaluations. No overlap remains after asserting this limit.} This defines a specific $2$-chain on each fiber of the bundle $\widehat{\mathcal{P}}_{g,n+1} \to \widehat{\mathcal{P}}_{g,n}$ that continuously maps to the surface $\Sigma - \cup_i D_i$ with degree 1. We denote each of these $2$-chains by $\Sigma - \cup_i D_i$ with an abuse of notation. Integrating $p$-forms over them generates a $(p-2)$-form on $\widehat{\mathcal{P}}_{g,n}$. A sketch of this setup is shown in figure~\ref{fig}.

Let us go over the contributions resulting from integrating the identity~\eqref{eq:11} individually. The first term yields
\begin{align}
	\int\limits_{\Sigma - \cup_i D_i} \langle \Omega_p | D \rangle
	\supset \left[ \; \int\limits_{\Sigma - \cup_i D_i} {F_A \over 2 \pi} \right]  \langle \Omega_{p-2} | \, ,
\end{align}
while the second term yields
\begin{align} \label{eq:14}
	\int\limits_{\Sigma - \cup_i D_i} \langle \Omega_p | D \rangle  &\supset
	- d \int\limits_{\Sigma - \cup_i D_i} \text{hor}_A   \langle \Omega_{p-1} |\eta \rangle 
	- \int\limits_{\partial (\Sigma - \cup_i D_i)}  \text{hor}_A \langle \Omega_{p-1} |\eta \rangle 
	\nonumber \\
	& = -  \int\limits_{\partial (\Sigma - \cup_i D_i)} s_\partial^\ast \langle \Omega_{p-1} | \eta \rangle
	 - \left[ \;  \int\limits_{\partial (\Sigma - \cup_i D_i)}  {s_\partial^\ast  A \over 2\pi} \right]  \langle \Omega_{p-2} | \, ,
\end{align}
on $\widehat{\mathcal{P}}_{g,n}$ upon using the Stokes' theorem in the first line and equation~\eqref{eq:10} in the second line. We use the ``fiber-first'' orientation for the operator-valued forms as in~\cite{Bergman:1994qq}. Note that the first term in the first equality vanishes since the integrand has only a single component along the fibers of $\widehat{\mathcal{P}}_{g,n+1} \to \widehat{\mathcal{P}}_{g,n} $. This can be seen by expanding $\text{hor}_A$ according to its definition~\eqref{eq:7}: the first term has only a single component along the fibers because of the $|\eta\rangle$ insertion, while for the second term this is manifest. 

We stress that the second line in~\eqref{eq:14} only holds in $\widehat{\mathcal{P}}_{g,n+1}'$. Indeed, the $| \eta \rangle$ insertion requires introducing phases for the local coordinate $w_0$. In the setting above, however, we only need to keep track of these phases on the boundary of the $2$-chain $\Sigma - \cup_i D_i$. In line with~\cite{Bergman:1994qq}, we choose these phases by identifying them with the positive tangents to the boundary components, oriented from the vantage point of the interior.  Accordingly, the fiber integrals in~\eqref{eq:14} take place over the section $s_\partial : \widehat{\mathcal{P}}_{g,n+1} \to  \widehat{\mathcal{P}}_{g,n+1}'$ at the boundary of the fibers of the bundle $\widehat{\mathcal{P}}_{g,n+1} \to \widehat{\mathcal{P}}_{g,n} $ describing these phase choices and the integrands contain the corresponding pullback map $s_\partial^\ast $ as shown above. We finally highlight that the last term in~\eqref{eq:11} does not contribute as in~\eqref{eq:14}.

Collecting all terms and rearranging shows that
\begin{align} \label{eq:15}
	\int\limits_{\Sigma - \cup_i D_i} \langle \Omega_p | D \rangle
	+  \int\limits_{\partial (\Sigma - \cup_i D_i)} s_\partial^\ast \langle \Omega_{p-1} | \eta \rangle
	&= {1 \over 2 \pi} \left[ \;
	\int\limits_{\Sigma - \cup_i D_i} F_A - \int\limits_{\partial (\Sigma - \cup_i D_i)} s_\partial^\ast A 
	\right] \langle \Omega_{p-2} |  \, .
\end{align}
We now see a structure similar to the Bergman--Zwiebach identity. To relate this to their result, we need to argue that the right-hand side is proportional to the Euler characteristic of the surface $\Sigma - \cup_i D_i$. Focusing on the integrals, we observe that shifting the connection $A$ by an arbitrary $1$-form respecting the constraints discussed above does not alter their combination. This already implies that the combination of integrals has to be topological in nature.

With this in mind, we consider a differentiable vector field $u$ on $\Sigma - \cup_i D_i$ that is positively tangent to the boundary components and has isolated zeros in the bulk. Such a vector field certainly exists and has finitely many zeros by compactness. Away from its zeros, the vector field $u$ can be used to define phases for the local coordinates $w_0$ around the zeroth puncture by setting $d w_0 (u) > 0$. This provides a section $s$ over the fibers of $\widehat{\mathcal{P}}_{g,n+1} \to \widehat{\mathcal{P}}_{g,n}$ away from the zeros of $u$ that is consistent with the  choices made for the boundary components earlier, i.e., $s \to s_\partial$ as we approach the boundary on the fibers. Inspect that the phase in question becomes ill-defined at the zeros of $u$ according to this prescription. Nonetheless, this feature remains harmless as far as the insertions at these points are concerned since the ghost dilaton $| D \rangle$ is annihilated by both $b_0^-$ and $L_0^-$ after all.

Having such a section $s$ allows us to express the curvature of the connection $A$ as $F_A = d(s^\ast A)$ sufficiently away from the zeros of $u$ given that $F_A$ is invariant and horizontal. This implies
\begin{align}
	\int\limits_{\Sigma - \cup_i D_i} F_A - \int\limits_{\partial (\Sigma - \cup_i D_i)} s_\partial^\ast A
	= - \sum_{j \, \in \, \text{zeros}} \lim \oint\limits_{\epsilon_j} s^\ast A \, ,
\end{align}
upon using the Stokes' theorem, where $\epsilon_j$ is a small circle around the the $j$th zero of $u$ oriented according to its interior (hence the minus sign). The limit above stands for shrinking this circle around the $j$th zero. Now, suppose that the vector field $u$ winds $\text{index}_j$ many times going counterclockwise around the circle $\epsilon_j$. Because of the defining relation $d w_0 (u) > 0$ and the conventions described above~\eqref{eq:4}, this corresponds to $- \text{index}_j$ many turns along the vertical direction $V$ in $\widehat{\mathcal{P}}_{g,n+1}'$. Integrating the connection $A$ around the phase direction once produces $2 \pi$ due to its construction described around~\eqref{eq:6}; therefore the limit evaluates to
\begin{align} \label{eq:18}
	{}\int\limits_{\Sigma - \cup_i D_i} F_A - \int\limits_{\partial (\Sigma - \cup_i D_i)} s_\partial^\ast A
	= 2 \pi \sum_{j \, \in \, \text{zeros}} \text{index}_j \, ,
\end{align}
over the fibers of $\widehat{\mathcal{P}}_{g,n+1} \to \widehat{\mathcal{P}}_{g,n}$. Invoking the Poincar\'e--Hopf theorem for surfaces with boundary~\cite{milnor1997topology} that straightforwardly adapts to our situation, we see that the right-hand side is simply $2 \pi$ times the Euler characteristic of the surface $\Sigma - \cup_i D_i$
\begin{align}
	\int\limits_{\Sigma - \cup_i D_i} F_A - \int\limits_{\partial (\Sigma - \cup_i D_i)} s_\partial^\ast A 
	= 2 \pi \, (2-2g-n) \, ,
\end{align}
which is indeed a topological invariant. We then obtain
\begin{align} \label{eq:19}
	\int\limits_{\Sigma - \cup_i D_i} \langle \Omega_p | D \rangle
	+  \int\limits_{\partial (\Sigma - \cup_i D_i)} s_\partial^\ast \langle \Omega_{p-1} | \eta \rangle
	&= (2-2g-n) \;  \langle \Omega_{p-2} | \, ,
\end{align}
and this is the identity presented in~\cite{Bergman:1994qq} by Bergman and Zwiebach. It is derived without explicitly evaluating the $|D\rangle$ and $|\eta \rangle$ insertions or introducing a metric on the surfaces for all $2g -2 + n > 0$---including the vacuum vertices with $g \geq 2$ that required a separate treatment before~\cite{Rahman:1995ee}. Restricted to acting on physical states, equation~\eqref{eq:19} is nothing but the soft dilaton theorem familiar from on-shell string amplitudes. We highlight that the relative sign of the first term above is flipped with respect to the identity presented in~\cite{Bergman:1994qq}. This can be traced back to the difference between the sign conventions of the operator-valued forms defined in~\cite{Bergman:1994qq} and those we adopt from~\cite{Erler:2019loq}. Compare the definition (3.49) and footnote 6 of~\cite{Erler:2019loq} with the definition (2.27) of~\cite{Bergman:1994qq}.

A similar line of reasoning presumably establishes analogous identities for the open-closed, supersymmetric, and unoriented settings or various combinations thereof. For instance, in the case of bosonic open-closed theory we find
\begin{align} \label{eq:21}
	\int\limits_{\Sigma - \cup_i D_i} \langle \Omega_p | D \rangle
	+  \int\limits_{\partial (\Sigma - \cup_i D_i)} s_\partial^\ast \langle \Omega_{p-1} | \eta \rangle
	&= \left(2-2g-n_{c} - b - { n_{o} \over 2} \right) \;  \langle \Omega_{p-2} | \, ,
\end{align}
following the chain of reasoning above for $2g - 2+n_{c} + b + n_{o} / 2 > 0$, where the right-hand side indeed involves the relevant Euler characteristic. Here $b$ is the number of open string boundaries and $n_{o,c}$ are the number of open and closed string punctures on $\Sigma$ respectively. In view of constraining phases at~\emph{all} boundaries according to our previous prescription, the only factor that requires an explanation is the extra $-n_o/2$ on top of the expected $-n_c - b $ at the right-hand side. This additional contribution can be justified as follows. According to our phase prescription on boundaries, whenever a boundary of the local coordinate patch around an open string puncture and the actual open string boundary intersect, we rotate the vector field $u$ defining phases by $\pi/2$ to keep it positively tangential to boundary. There are $2 n_o$ such rotations resulting from these corners, which end up contributing to the index of the vector field $u$ by $ -(2 n_o)(\pi/2) / (2\pi) = -n_o/2  $ in total. The overall sign is due to the orientation. Through~\eqref{eq:18}, this becomes the aforementioned extra factor in~\eqref{eq:21}.

The fact that~\eqref{eq:19} holds without introducing metrics suggests that the dilaton theorem (and its consequences, such as the vanishing on-shell action~\cite{Erler:2022agw}) holds true for any bosonic closed string field theory. Indeed, it is still possible to establish the fact that shifting the ghost dilaton amounts to modifying the string coupling constant following the background independence arguments in~\cite{Bergman:1994qq,Rahman:1995ee}: all we need to do is to appropriately modify the recursion relations satisfied among string vertices and $\mathcal{B}$-spaces, such as those presented in section 3 in~\cite{Bergman:1994qq}, to include the effects of the boundary insertions of the state $|\eta \rangle$ that are described by ``$\mathcal{L}$'' and general ``$\mathcal{K}$''. The rest of the proof remains unchanged after taking this straightforward (but somewhat tedious) modification into account.

Before we conclude, it is helpful to remark on the relation between our discussion and the derivation presented in~\cite{Bergman:1994qq}. Rather than giving a general topological argument, the authors explicitly evaluated the left-hand side of~\eqref{eq:19} using local coordinates. Further assuming that these local coordinates are induced by conformal metrics in a certain manner, they observed that the states $|D\rangle$ and $|\eta \rangle$ can be traded for the bulk and geodesic curvatures of these metrics respectively, which produced the Euler characteristic upon fiber integration via the Gauss--Bonnet theorem. In our setting, this approach simply amounts to choosing a specific connection $A$---namely the Levi-Civita connection, given similar to equation (5.16) of~\cite{Bergman:1994qq}. Ultimately, this choice has no bearing on the identity~\eqref{eq:19} however: our argument is manifestly independent of the particular connection/local coordinates used, so metrics should be regarded as a convenient device for evaluating the individual terms on the left-hand side.

\section*{Acknowledgments}

We thank Barton Zwiebach for raising this issue and Ted Erler and Ivo Sachs for discussions. The posting of this paper is coordinated with~\cite{Mamade}, which contains related results. This work is supported by the Excellence Cluster Origins of the Deutsche Forschungsgemeinschaft (DFG, German Research Foundation) under Germany’s Excellence Strategy EXC-2094 390783311 and EXC 2094/2: ORIGINS~2. This research was supported in part by the International Centre for Theoretical Sciences (ICTS) for participating in the program - Worldsheet String Theory and String Field Theory 2026 (code: ICTS/WSTSFT2026/11).

\providecommand{\href}[2]{#2}
	
\end{document}